\documentclass[10pt,twocolumn,a4paper]{article}
\usepackage[a4paper,margin=1.8cm,columnsep=0.6cm]{geometry}
\usepackage[T1]{fontenc}
\usepackage[utf8]{inputenc}
\usepackage{mathptmx}
\usepackage[version=4]{mhchem}
\usepackage{amsmath,amssymb,bm}
\usepackage{graphicx}
\usepackage{booktabs}
\usepackage{siunitx}
\usepackage{braket}
\usepackage{xcolor}
\usepackage[font=small,labelfont=bf]{caption}
\usepackage[numbers,sort&compress]{natbib}
\usepackage[hidelinks]{hyperref}
\usepackage{placeins}
\graphicspath{{figures/}}

\DeclareSIUnit\angstrom{\text{\AA}}

\newcommand{\Xs}{\tilde{X}}
\newcommand{\As}{\tilde{A}}
\newcommand{\Bs}{\tilde{B}}
\newcommand{\Ds}{\tilde{D}}
\newcommand{\Is}{\tilde{I}}
\newcommand{\App}{A^{\prime\prime}}
\newcommand{\Ap}{A^{\prime}}
\newcommand{\Ha}{\ensuremath{\mathrm{Ha}}}

\begin{document}

\twocolumn[{%
\begin{center}
{\LARGE\bfseries Characterizing Conical Intersections in Water Beyond Energy Gaps with Quantum Algorithms\par}

\vspace{12pt}
{\small
\textbf{Samir Belaloui}$^{*}$, \textbf{Nacer Eddine Belaloui}, \textbf{Mohamed Taha Rouabah}, \textbf{Achour Benslama}\\[2pt]
Constantine Quantum Technologies; Laboratoire de Physique Math\'ematique et Subatomique,\\
Fr\`eres Mentouri University Constantine 1, Constantine, Algeria\\
$^{*}$\texttt{samir.belaloui@doc.umc.edu.dz}\par}
\end{center}
\vspace{4pt}
\begin{minipage}{\textwidth}
\small\textbf{Abstract.} We study the conical intersections (CIs) of the water molecule with variational quantum algorithms (VQAs), in a CAS(8,6)/6-31G** model mapped to 12 qubits and with noiseless statevector simulations. A small energy gap is not enough to prove a CI. We therefore write the properties of a two-state CI as eleven conditions, and we apply them to every candidate found in a classical SA-CASSCF scan of the three internal coordinates. Five points among eight are accepted. They are the two known intersections between the ground state and the second excited state at the linear H--O--H and O--H--H arrangements, one crossing between the second and third states of $\Ap$ symmetry, and two points of the seam between the first two states of $\App$ symmetry. We then locate four intersections, one of each kind, with an adaptive subspace-search VQE that conserves the spin and the spatial symmetry, using only energies and overlaps. The two slopes of each cone agree with the analytic values within 0.3\,\%, and both states of each pair have a Berry phase of $\pi$ on the loops around the intersection and zero on the control loops. The $\App$ seam is followed from short H--H distances to the region of the single point known from the literature. It lies about \SI{3}{eV} lower in energy, and we show that this difference comes mostly from the atomization energy, which our valence model underestimates. We also describe the situations where a quantum algorithm misses the intersection, and we compare with the variational quantum deflation and the quantum subspace expansion.

\vspace{3pt}
\end{minipage}
\vspace{12pt}
}]

\section{Introduction}
Conical intersections (CIs) are points where two adiabatic potential energy surfaces of a molecule become degenerate. They allow an excited molecule to return to a lower electronic state without emitting light, and they control many photochemical processes.\cite{Yarkony1996,DomckeYarkonyKoppel2011} At a CI between two states, the degeneracy is lifted linearly in two independent directions, which define the branching plane, and it is kept in the other $N_\mathrm{int}-2$ internal directions, which form the seam.\cite{Yarkony1996,Yarkony2001} A small energy gap is therefore not enough to claim a CI. A weakly avoided crossing or a glancing (Renner--Teller) contact also gives a small gap,\cite{Yarkony1996,Gamallo2021} and the position of a CI changes with the basis set and the active space.\cite{SnyderMazziotti2011,KadukVanVoorhis2010} A second signature is the geometric phase. For a real Hamiltonian, an adiabatic state that is transported around a closed loop changes sign if the loop encloses a CI,\cite{HerzbergLonguetHiggins1963,MeadTruhlar1979} which is a special case of the Berry phase.\cite{Berry1984,Halasz2007}

The water molecule is one of the best studied examples. The seams of the two intersections between the ground state and the second excited singlet state, at the linear arrangements H--O--H and O--H--H, were computed by Yarkony,\cite{Yarkony1998} and Dobbyn and Knowles built a diabatic representation around both.\cite{DobbynKnowles1997} At these linear geometries one of the two crossing states is doubly degenerate, so a third state is degenerate with the pair.\cite{DobbynKnowles1997,An2022} Snyder and Mazziotti found a point of the H--O--H seam with the anti-Hermitian contracted Schr\"odinger equation.\cite{SnyderMazziotti2011} Vib\'ok \textit{et al.}\ integrated the nonadiabatic coupling around both intersections and obtained a phase close to $\pi$ on small loops.\cite{Vibok2004} These intersections, together with the Renner--Teller coupling between the first two excited states near linearity, govern the photodissociation of water in its second absorption band.\cite{vanHarrevelt2000a,vanHarrevelt2000b,Jiang2012,Han2023} At higher energies, Dixon \textit{et al.}\ proposed a near degeneracy between the first excited state and a higher one at long O--H bonds as the path of an indirect decay,\cite{Dixon2013} and An \textit{et al.}\ located the lowest point of this intersection with high-level multireference calculations, at strongly stretched bonds.\cite{An2022} They reported this single point only, without the seam or the couplings.

Several quantum algorithms have been applied to CIs in the last few years. The state-averaged orbital-optimized VQE (SA-OO-VQE) was introduced for the ground and excited states of formaldimine,\cite{Yalouz2021} and its analytic gradients were used to optimize a minimum energy CI.\cite{Omiya2022} The contracted quantum eigensolver was used for the seam of \ce{H3+}\cite{WangMazziotti2024} and compared with the variational quantum deflation (VQD) at a CI of cytosine.\cite{Wang2025cytosine} Zhao \textit{et al.}\ computed the CIs of ethylene and \ce{H3} on a superconducting processor from the ground states of two symmetry sectors.\cite{Zhao2024} Koridon \textit{et al.}\ proposed to detect a CI through the Berry phase of the ground state around a loop,\cite{Koridon2024} and the geometric phase interference was observed in a trapped-ion simulator.\cite{Valahu2023} Adaptive state-averaged solvers with several reference states and a final subspace diagonalization can compute several states with one circuit.\cite{Parrish2019,Grimsley2025} In our previous work,\cite{Belaloui2026} we used VQD and a constrained VQE for small active spaces of water and methanimine. The results depended strongly on the ansatz and on the optimizer, and a small energy gap was our only evidence for the intersection.

For a rigorous analysis of CI points, it is not enough to search only for vanishing energy gaps between energy levels. Avoided crossings, glancing contacts, or numerical inaccuracies may lead to small enough energy gaps that could be confused with true conical intersections~\cite{Yarkony1996, An2022}.
Therefore, one of the main contributions of this paper is to introduce a more rigorous workflow to identify CI points. We write down the properties that a two-state CI must have, in addition to checks and robustness tests, as a list of numerical criteria. These criteria are then applied to every candidate CI, and only the points that satisfy them are passed to the quantum algorithms stage.

In this paper, we treat several intersections of different kinds in the same molecule and the same active space. They are the two linear points, a crossing between the second and third states of one symmetry, and a crossing between the lowest states of two different symmetries of the symmetric molecule. For each one we compute the two slopes of the cone, its tilt and the Berry phase of both states, from quantities that a quantum computer can measure, namely energies and overlaps. We also look for the situations where a method that should be exact misses the intersection. All the quantum calculations, such as the sub-space search VQE (SSVQE)\cite{Nakanishi2019}, are noiseless statevector simulations. The orbitals and the starting geometries come from classical SA-CASSCF calculations, and the exact diagonalization of the active space Hamiltonian is used only to check the results.

The paper is organized as follows. In Section~\ref{sec:theory}, we define the coordinates and the notation, and we recall the local description of a CI. Section~\ref{sec:methods} gives the computational details. The results are presented in Section~\ref{sec:results} and discussed in Section~\ref{sec:discussion}. Section~\ref{sec:conclusion} concludes the paper, and the circuit and measurement costs are estimated in Appendix~\ref{app:res}.

\section{Theoretical background}\label{sec:theory}

\subsection{Coordinates and notation}\label{sec:coords}
\begin{figure}[!t]
\centering
\includegraphics[width=0.62\columnwidth]{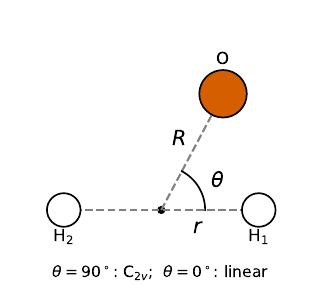}
\caption{Jacobi coordinates of water: $r$ is the H--H distance, $R$ the distance from O to the middle of H--H, and $\theta$ the angle between them.}
\label{fig:jacobi}
\end{figure}

We use Jacobi coordinates, as in Refs.~\citenum{Yarkony1998} and \citenum{SnyderMazziotti2011}: $r$ is the H--H distance, $R$ is the distance between the oxygen atom and the middle of H--H, and $\theta$ is the angle between the two lines (Figure~\ref{fig:jacobi}). The value $\theta=\SI{90}{\degree}$ corresponds to symmetric ($C_{2v}$) geometries and $\theta=0$ to linear ones (H--O--H if $R<r/2$ and O--H--H if $R>r/2$). The bond angle is written $\angle\mathrm{HOH}$.

The electronic states are labeled by their symmetry. The molecule always has at least the $C_s$ symmetry of the reflection through its plane, and each state is either symmetric ($\Ap$) or antisymmetric ($\App$) under it. In $C_{2v}$ there are four irreducible representations (irreps): $A_1$ and $B_2$ become $\Ap$, and $B_1$ and $A_2$ become $\App$, when the symmetry is lowered to $C_s$. At linear geometries, a $\Sigma^+$ state is nondegenerate and a $\Pi$ state is doubly degenerate, with one $\Ap$ and one $\App$ component. The label $n^{2S+1}\Gamma$ means the $n$-th state of spin multiplicity $2S+1$ in the irrep $\Gamma$. All the states of this work are singlets, and we often write $2\Ap$ for $2^1\Ap$. We also use the spectroscopic labels of water: $\Xs$ is the ground state, $\As$, $\Bs$ and $\Ds$ are excited singlet states, and $\Is$ is a higher $^1A_2$ state, as in An \textit{et al.}\cite{An2022} With this notation, the intersections of the introduction are $\Xs/\Bs$ ($1^1\Ap/2^1\Ap$, a $^1\Sigma^+/{}^1\Pi$ crossing at both linear arrangements) and $\As/\Is$ ($1^1B_1/1^1A_2$ in $C_{2v}$).

\subsection{Local description of a conical intersection}
A CI is a point of the nuclear configuration space where two adiabatic electronic states have the same energy, that is, where they are degenerate. It is conical because of the way the degeneracy is lifted. The gap grows linearly with the distance in two directions, and around the point the two surfaces form a double cone. Close to a CI between the states $I$ and $J$, the two states can be described by a $2\times2$ diabatic matrix $\mathbf H^\mathrm d$. The degeneracy needs two conditions, $H^\mathrm d_{11}=H^\mathrm d_{22}$ and $H^\mathrm d_{12}=H^\mathrm d_{21}=0$, so the seam of a triatomic molecule is a line.\cite{Yarkony1996} The two directions that lift the degeneracy are given by the vectors $\mathbf g$ and $\mathbf h$. These vectors depend on the arbitrary rotation between the two degenerate states. We use the rotation that makes them orthogonal,\cite{FdezGalvan2016,Omiya2022} with the longer one called $\mathbf g$, and we define the two slopes of the cone, $\sigma_1$ and $\sigma_2$, as their lengths:
\begin{gather}
\mathbf g=\tfrac12\nabla\!\left(H^\mathrm d_{11}-H^\mathrm d_{22}\right),\qquad \mathbf h=\nabla H^\mathrm d_{12} = \nabla H^\mathrm d_{21},\notag\\
\sigma_1=\|\mathbf g\|\ \ge\ \sigma_2=\|\mathbf h\|,\qquad \mathbf g\cdot\mathbf h=0 .
\label{eq:gh}
\end{gather}
With $x$ and $y$ the displacements along the unit vectors $\hat{\mathbf x}=\mathbf g/\sigma_1$ and $\hat{\mathbf y}=\mathbf h/\sigma_2$, and $\rho=(x^2+y^2)^{1/2}$, the Hamiltonian reads\cite{Yarkony2001}
\begin{equation}
\mathbf H^\mathrm d=(E_\mathrm{CI}+s_xx+s_yy)\,\mathbf 1+\sigma_1 x\,\sigma_z+\sigma_2 y\,\sigma_x+O(\rho^2),
\label{eq:hd}
\end{equation}
where $(s_x,s_y)$ is the gradient of the mean energy in the branching plane. In polar coordinates $(\rho,\varphi)$, the two energies are\cite{Omiya2022}
\begin{equation}
E_\pm=E_\mathrm{CI}+\rho\Big(s_x\cos\varphi+s_y\sin\varphi\pm d_{gh}\sqrt{1+\Delta_{gh}\cos2\varphi}\Big),
\label{eq:cone}
\end{equation}
with the pitch $d_{gh}=[(\sigma_1^2+\sigma_2^2)/2]^{1/2}$ and the asymmetry $\Delta_{gh}=(\sigma_1^2-\sigma_2^2)/(\sigma_1^2+\sigma_2^2)$.\cite{FdezGalvan2016} The tilt of the cone is measured by\cite{Yarkony2001,FdezGalvan2016}
\begin{equation}
\tau=\left(\frac{s_x}{\sigma_1}\right)^2+\left(\frac{s_y}{\sigma_2}\right)^2 ,
\label{eq:tau}
\end{equation}
The cone is peaked if $\tau<1$ (the upper sheet rises and the lower sheet falls in every direction) and sloped if $\tau>1$.

To locate a CI we use the linearized conditions of Yarkony:\cite{Yarkony1996}
\begin{equation}
\Delta E_{IJ}+2\,\mathbf g\cdot\delta\mathbf R=0,\qquad \mathbf h\cdot\delta\mathbf R=0 ,
\label{eq:newton}
\end{equation}
where $\Delta E_{IJ}$ is the energy difference at the current geometry. These two equations do not fix the displacement completely, so we take the smallest $\delta\mathbf R$ that satisfies them and repeat the step.

\subsection{Geometric phase}
For a real Hamiltonian the states can be chosen real, and only their sign is free. Along a closed loop we fix the sign of each state so that its overlap with the state at the previous point is positive. The Berry phase is then\cite{Koridon2024}
\begin{equation}
\gamma_C=\arg\braket{\Psi(\text{first point})|\Psi(\text{after one turn})} ,
\label{eq:berry}
\end{equation}
which can only be 0 or $\pi$. In practice it is given by the sign of the product of the overlaps between consecutive points. It equals $\pi$ if the loop encloses one CI (or an odd number) and 0 if it encloses none.\cite{HerzbergLonguetHiggins1963,Koridon2024} We also follow the mixing angle between the adiabatic pair and a fixed frame, which changes by $\pi$ around a CI, like the adiabatic-to-diabatic angle of Vib\'ok \textit{et al.}\cite{Vibok2004}

\section{Computational details}\label{sec:methods}

\subsection{SA-CASSCF model and global scan}
All the calculations use the state-averaged CASSCF method with eight electrons in six orbitals (five $a'$ and one $a''$; the O~$1s$ orbital stays doubly occupied) and the 6-31G** basis set, with PySCF.\cite{PySCF2020} The $C_s$ symmetry is imposed at every geometry, and the singlet spin is enforced with a penalty of \SI{0.5}{\Ha} on $\hat S^2$. The states averaged at each stage, with equal weights, are given in Table~\ref{tab:sa}. A different state average gives different orbitals and therefore a slightly different Hamiltonian, so we only compare numbers obtained with the same average, unless stated. All the energies are given relative to $E_\mathrm{ref}=\SI{-76.024355}{\Ha}$, the ground state energy of the scan model at the experimental geometry ($r_\mathrm{OH}=\SI{0.9578}{\angstrom}$, $\angle\mathrm{HOH}=\SI{104.48}{\degree}$). In this model the vertical excitation energy of $1^1\App$ is \SI{7.80}{eV}. The active space contains valence orbitals only, so it cannot describe the Rydberg character of the excited states of water.\cite{DobbynKnowles1997}

\begin{table}[!t]
\caption{States averaged (equal weights) at each stage, and number of reference states of the SSVQE. The classical refinement averages the pair, the states below it and one state above it, in one irrep.}
\label{tab:sa}
\centering\footnotesize\setlength{\tabcolsep}{3pt}
\resizebox{\columnwidth}{!}{\begin{tabular}{lllll}
\toprule
stage & pair & \multicolumn{2}{l}{states averaged} & refs.\\
 & & classical & SSVQE & \\
\midrule
global scan & all & $4\,\Ap+3\,\App$ & --- & ---\\
$\Xs/\Bs$ H--O--H & $1\Ap/2\Ap$ & $1$--$3\,\Ap$ & $1$--$2\,\Ap$ & 2\\
$\Xs/\Bs$ O--H--H & $1\Ap/2\Ap$ & $1$--$3\,\Ap$ & $1$--$2\,\Ap$ & 2\\
$\As/\Is$ (P7, P8) & $1\App/2\App$ & $1$--$3\,\App$ & $1$--$2\,\App$ & 2\\
$\Bs/\Ds$ type & $2\Ap/3\Ap$ & $1$--$4\,\Ap$ & $1$--$3\,\Ap$ & 4\\
seam tracing & $1B_1/1A_2$ & --- & $1B_1+1A_2$ & 1 per sector\\
QSE & $1\App/2\App$ & --- & $1$--$3\,\App$ & 1\\
\bottomrule
\end{tabular}}
\end{table}

The scan uses the grid $\theta=0,15,\dots,\SI{90}{\degree}$, $R=0,0.2,\dots,\SI{2.4}{\angstrom}$ and $r=0.6,0.8,\dots,\SI{3.4}{\angstrom}$. Without the duplicated points at $R=0$ and the geometries with an O--H distance below \SI{0.75}{\angstrom}, 928 geometries remain, and all of them converged. Four $\Ap$ and three $\App$ singlets were computed at each point. We then took the local minima of the $1\Ap/2\Ap$, $2\Ap/3\Ap$ and $1\App/2\App$ gaps below \SI{0.6}{eV}, without the points on the outer edge of the grid or near dissociation, and we kept at most three of them for each pair. This gives eight starting points. From each one we searched for a minimum energy CI with the gradient projection method,\cite{Bearpark1994} using the analytic SA-CASSCF gradients and nonadiabatic couplings of PySCF, inside the box $r_\mathrm{OH}\le\SI{3.0}{\angstrom}$, $r_\mathrm{HH}\ge\SI{0.5}{\angstrom}$. When the search did not converge inside the box, we went back to the starting point and moved it onto the seam with the steps of Eq.~\eqref{eq:newton}. The result is then a point of the seam and not its minimum. This procedure gave eight candidates.

\subsection{Verification conditions}\label{sec:conditions}
A candidate is only a point where two states seem to be degenerate. To decide whether it is a CI, we test it with the eleven conditions of Table~\ref{tab:checks}. They are of three kinds, and all of them except C11 are evaluated with the same SA-CASSCF model as the search.

The \emph{necessary conditions} (C1--C5) are the properties of a two-state CI itself. C1 asks for a zero gap, which must also be small compared with the gaps measured on the loops of C4. C2 asks for two nonzero slopes, $\sigma_1$ and $\sigma_2$ of Eq.~\eqref{eq:gh}, with a ratio that is not too small. If one slope vanishes, the degeneracy is lifted in one direction only, and the point is a glancing contact or a crossing allowed by symmetry. C3 estimates how far the point is from the exact seam, as the length of the next step of Eq.~\eqref{eq:newton}. Since C1 already requires a negligible gap, C3 can only give a warning. C4 checks the shape of the cone. On three loops of increasing size around the point (Section~\ref{sec:diab}), the gap must grow linearly with the size of the loop and follow Eq.~\eqref{eq:cone}. An avoided crossing gives a gap that hardly depends on the loop size, and a glancing contact gives a gap that grows quadratically, so both fail this test. C5 is the geometric phase. Both states must change sign on every loop that encloses the point, the mixing angle must turn by $\pi$, and the states must be followed continuously. A control loop of the same size that does not enclose the point must give no sign change, which shows that the sign comes from the point and not from an error in the transport.

The \emph{validity checks} (C6--C9) make sure that the two-state picture applies. C6 asks that the two states be eigenvectors of one Hamiltonian matrix, with the same geometry, orbitals and state average; otherwise their energies cannot be compared. C7 checks that both states are singlets. C8 checks that they belong to the same $C_s$ irrep and that an in-plane motion of the nuclei couples them, because states of different irreps are not coupled and simply cross. C9 checks that the other states of the same irrep are far enough for the two-state model of Eq.~\eqref{eq:hd}.

The \emph{robustness tests} (C10 and C11) ask whether the point belongs to a real seam of the molecule. C10 follows the direction of the seam, perpendicular to the branching plane. Since the seam is curved, a straight step leaves it slowly, and the gap must grow at least as $|q|^{1.5}$ with the step $q$. C11 repeats the search with a larger basis set.

A candidate is accepted when the nine required conditions, C1, C2 and C4--C10, pass. The thresholds are our own choices. If we multiply or divide the slope and isolation thresholds of C2, C8 and C9 by two, no verdict changes (Table~S2).

\begin{table*}[!t]
\caption{Conditions applied to every CI candidate. The necessary conditions (C1--C5) are the properties that a two-state CI must have. The validity checks (C6--C9) verify that the two-state model applies at this point. The robustness tests verify that the point belongs to a seam (C10) and that the CI persists in a larger basis set (C11). C1--C10 are evaluated with the same SA-CASSCF model, and the numerical thresholds are our choices. A candidate is accepted when C1, C2 and C4--C10 all pass, and it is not accepted if any of them fails. C3 can only give a warning, and C11 is reported separately, so these two do not decide the verdict. The five accepted CIs pass all eleven conditions.}
\label{tab:checks}
\footnotesize
{\begin{tabular}{@{}llp{0.76\textwidth}@{}}
\toprule
& Condition & Criteria\\
\midrule
\multicolumn{3}{l}{\textit{Necessary conditions}}\\
C1 & degeneracy & $\Delta E\le10^{-6}\,\Ha$ and $\le1\,\%$ of the smallest linear-model loop gap, $2\sigma_2\rho_\mathrm{min}$ ($\rho_\mathrm{min}=\SI{0.004}{bohr}$)\\
C2 & branching plane & $\sigma_1,\sigma_2\ge\SI{2e-3}{\Ha\per bohr}$ and $\sigma_2/\sigma_1\ge0.05$\\
C3 & on the seam & first-order distance to exact degeneracy, the norm of the smallest step of Eq.~\eqref{eq:newton}, $\le\SI{1e-3}{bohr}$ (warning only)\\
C4 & conical splitting & on loops of $\rho=0.004$, 0.008, \SI{0.016}{bohr} (16 points each): mean gap $\propto\rho^p$ with $p=1\pm0.2$; relative rms deviation of the gap from Eq.~\eqref{eq:cone} on the smallest loop $\le0.25$, and spread of gap$/\rho$ between the loop sizes $\le0.25$\\
C5 & geometric phase & $\gamma_C=\pi$ for both states on the enclosing loops and mixing angle turning by $\pi$ (tolerance $0.15\pi$), with continuous transport (diagonal overlaps between consecutive points $\ge0.7$, singular values of the pair overlap $\ge0.9$); $\gamma_C=0$ on a control loop\\
\multicolumn{3}{l}{\textit{Validity checks}}\\
C6 & common model & both states are eigenvectors of one CI matrix (same geometry, orbitals, active space and SA solution): $|H_{IJ}|<10^{-7}\,\Ha$ and $H_{II}$ equal to the SA-CASSCF root energies\\
C7 & same spin & $\langle\hat S^2\rangle=0$ to numerical precision for both states\\
C8 & symmetry, coupling & both states in one $C_s$ irrep; $\mathbf g$ and $\mathbf h$ in the molecular plane; $\|\mathbf h\|\ge\SI{2e-3}{\Ha\per bohr}$ in internal coordinates, so that internal motion couples the pair\\
C9 & sector isolation & other roots of the same irrep $\ge\SI{5e-3}{\Ha}$ away (at both linear points the degenerate $\App$ component of $\Pi$ lies in the other $C_s$ irrep)\\
\multicolumn{3}{l}{\textit{Robustness tests}}\\
C10 & seam persistence & steps of 0.01--\SI{0.08}{bohr} along the seam tangent: gap$/$(linear-model gap) $\le0.2$ at the smallest step, and gap $\propto|q|^p$ with $p\ge1.5$ above a noise floor of \SI{5e-8}{\Ha}\\
C11 & model sensitivity & the CI and two nonzero slopes persist when the search is repeated in CAS(8,6)/aug-cc-pVDZ\\
\bottomrule
\end{tabular}}
\end{table*}

\subsection{Qubit Hamiltonian and ADAPT-SSVQE}
At each geometry, the active space Hamiltonian, written with the integrals of the SA-CASSCF orbitals, is mapped to 12 qubits with the Jordan--Wigner transformation (qubits 0--5 for the $\alpha$ spin orbitals and 6--11 for the $\beta$ ones), which gives between 880 and 1070 Pauli strings depending on the geometry. The simulation is done in the sector with $N=8$ electrons and $S_z=0$ (225 determinants), and inside one irrep (125 $\Ap$ and 100 $\App$ determinants). In the full 12-qubit space at the $\As/\Is$ geometry, the $\Ap$ ground state and three triplet states (nine levels) lie below the two singlets that we want. An ansatz that does not conserve the particle number, the spin and the symmetry can therefore converge to other states.

\paragraph{Ansatz.} The circuit is a product of exponentials of spin-free generators. With the spin-summed operators $\hat E_{pq}=\sum_{\sigma}\hat a^\dagger_{p\sigma}\hat a_{q\sigma}$ ($p,q$ are spatial orbitals), the generators are the singles $\hat E_{pq}-\hat E_{qp}$ and the doubles $\hat E_{pq}\hat E_{rs}-\hat E_{sr}\hat E_{qp}$. They commute with $\hat N$ and $\hat S^2$, and we keep only those that are totally symmetric in $C_s$, so the circuit never leaves the sector of its reference state ($\langle\hat S^2\rangle<10^{-27}$ for the CIs of Table~\ref{tab:R1}). The generators are selected with the ADAPT criterion,\cite{Grimsley2019} using the gradient of the state-averaged energy,\cite{Grimsley2025} in batches of 8 (24 for $\Bs/\Ds$). The circuit stops growing when all the gradients are below \SI{e-5}{\Ha} or when a new batch changes the cost by less than \SI{e-10}{\Ha}.

\begin{figure*}[!t]
\centering
\includegraphics[width=0.92\textwidth]{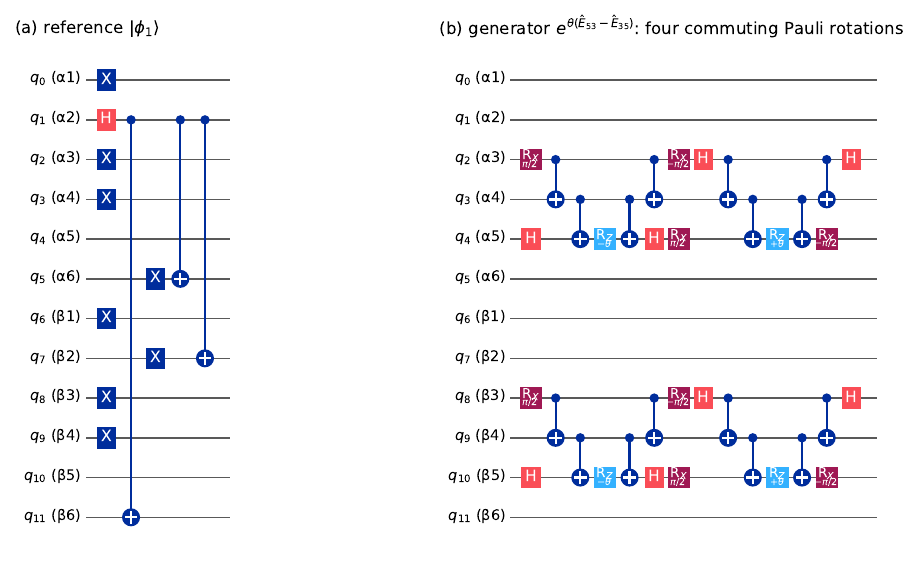}
\caption{The ansatz circuit components. The qubits $q_0$ to $q_5$ encode the $\alpha$/up-spin sector, and the qubits $q_6$ to $q_{11}$ encode the $\beta$/down-spin sector. (a) First reference state $\ket{\phi_1}$ of the $\As/\Is$ pair at P8, the open-shell singlet CSF of Eq.~\eqref{eq:csf}. (b) One spin-free single excitation, $\hat E_{53}-\hat E_{35}$: four commuting Pauli rotations of weight 3, which cost 16 CNOT gates.}
\label{fig:gates}
\end{figure*}

\begin{figure*}[!t]
\centering
\includegraphics[width=\textwidth]{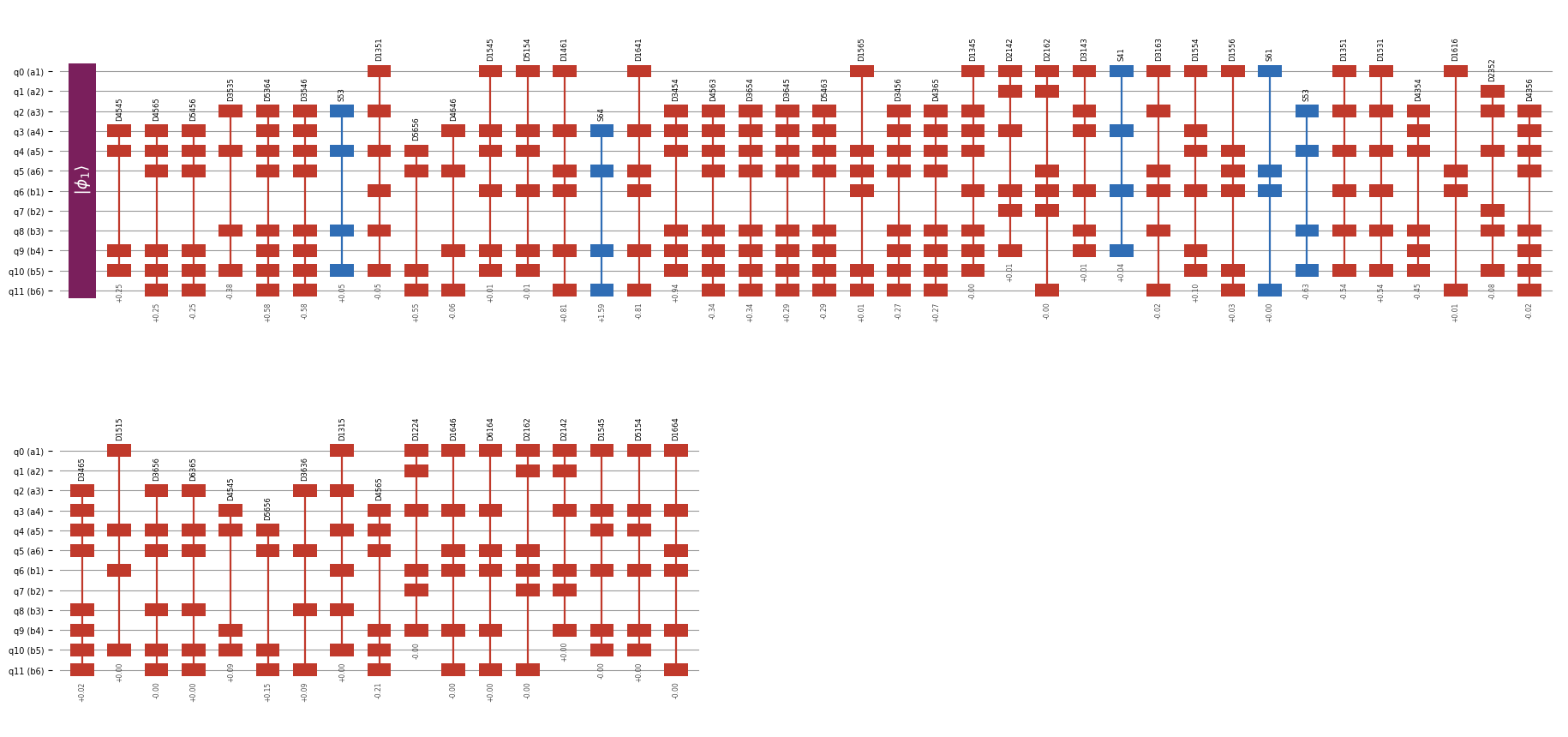}
\caption{Complete ADAPT circuit of the $\As/\Is$ pair at P8 (56 generators). The first column, labeled $\ket{\phi_1}$, is the preparation of the reference CSF of Figure~\ref{fig:gates}(a). Each other column is one generator, drawn on the qubits that it excites (blue: singles; red: doubles; the Jordan--Wigner $Z$ strings are not drawn), with its optimized angle.}
\label{fig:ansatz}
\end{figure*}

The reference states $\ket{\phi_i}$ are the lowest singlet configuration state functions (CSFs) of the target irrep. A CSF is a combination of the few determinants that share one spatial occupation, chosen so that it is an eigenfunction of $\hat S^2$. A closed-shell CSF is a single determinant $\ket{\Phi_0}$ and is prepared with $X$ gates. An open-shell singlet, with one electron moved from orbital $i$ to orbital $a$ of the same up/down ($\alpha$/$\beta$) spin sector, is
\begin{equation}
\ket{\phi}=\frac{1}{\sqrt2}\,\hat E_{ai}\ket{\Phi_0}=\frac{1}{\sqrt2}\left(\ket{\Phi_{i_\alpha}^{a_\alpha}}+\ket{\Phi_{i_\beta}^{a_\beta}}\right),
\label{eq:csf}
\end{equation}
It is prepared with one Hadamard gate, $X$ gates and a few CNOT gates (Figure~\ref{fig:gates}a). In Figure~\ref{fig:ansatz} this preparation is drawn as one block labeled $\ket{\phi_1}$.

\paragraph{SSVQE.} All the target states are prepared with the same circuit $U(\bm\theta)$ applied to the orthogonal references $\ket{\phi_i}$, and the sum of their energies is minimized with equal weights. This method is called subspace-search VQE\cite{Nakanishi2019}. With equal weights the cost function does not change when the degenerate states are rotated among themselves, which is what we need at a CI. The individual states are obtained at the end by diagonalizing $\hat H$ in the small subspace of the optimized states, as in MC-VQE.\cite{Parrish2019} We use the BFGS optimizer with exact gradients. Table~S1 compares this choice with weighted SSVQE and with other optimizers.

The orbitals are those of a classical SA-CASSCF calculation that averages exactly the states computed by the SSVQE (Table~\ref{tab:sa}). They are therefore not the orbitals of the classical refinement, which also averages one state above the pair. The SSVQE and the exact diagonalization use the same orbitals, so they solve the same Hamiltonian. We checked this choice by putting the SSVQE inside the orbital optimization (SA-OO-VQE\cite{Yalouz2021,Omiya2022}) at the four starting geometries, and the energies change by at most \SI{1.7e-7}{\Ha}.

A state is accepted if its energy variance $\braket{\Psi|(\hat H-E)^2|\Psi}$ is below \SI{e-8}{\Ha^2}.\cite{Wang2025cytosine} This test needs no exact diagonalization. If it fails, one more reference state is added (two at most) and the optimization continues; the states of the extra references are discarded. For the $\Bs/\Ds$ pair the threshold is \SI{e-5}{\Ha^2}, because the geometries displaced out of the $C_{2v}$ plane need many more generators. The errors in the tables are always computed against exact diagonalization.

\subsection{VQD and QSE}
\paragraph{VQD.} For comparison we use VQD, the method of our previous work,\cite{Belaloui2026} with the same generator pool and optimizer. The first excited state minimizes
\begin{equation}
F(\bm\theta_1)=\braket{\Psi(\bm\theta_1)|\hat H|\Psi(\bm\theta_1)}+\beta\left|\braket{\Psi(\bm\theta_1)|\Psi(\bm\theta_0)}\right|^2 ,
\label{eq:vqd}
\end{equation}
where $\Psi(\bm\theta_0)$ is the lowest state of the irrep, found before, and $\beta=0.02$, 0.1 or \SI{1.0}{\Ha}. Each state has its own circuit.

\paragraph{QSE.} The quantum subspace expansion\cite{McClean2017} builds trial states $\sum_\mu C_\mu\hat O_\mu\ket{\psi_0}$ from a reference $\ket{\psi_0}$ and solves the generalized eigenvalue problem $\mathbf H\mathbf C=\mathbf S\mathbf C\mathbf E$, with $H_{\mu\nu}=\braket{\psi_0|\hat O_\mu^\dagger\hat H\hat O_\nu|\psi_0}$ and $S_{\mu\nu}=\braket{\psi_0|\hat O_\mu^\dagger\hat O_\nu|\psi_0}$. Our reference is the lowest singlet $\App$ state. The level $K=1$ uses the identity and the 26 operators $\hat E_{pq}$ that conserve the $C_s$ symmetry, and the level $K=2$ adds the products $\hat E_{pq}\hat E_{rs}$. The matrices are built from the reduced density matrices (RDMs) of the reference, up to order 4 for $K=1$ and up to order 6 for $K=2$. We also test two smaller sets. Variant A adds to $K=1$ only 15 products of $B_2$ symmetry in $C_{2v}$, because at $\theta=\SI{90}{\degree}$ the reference is a pure $B_1$ (or $A_2$) state and only a $B_2$ operator can reach its partner. Variant B adds the 20 products with the largest residual for the second $K=1$ root and needs no symmetry labels. Away from \SI{90}{\degree} the $C_{2v}$ labels of the orbitals are only approximate, and when they are not reliable variant A selects its 15 products by the residual too.

\subsection{Branching vectors and loops from energies and overlaps}\label{sec:diab}
We compute $\mathbf g$ and $\mathbf h$ from energies and overlaps only, without analytic derivatives. At the point $\mathbf X_0$ and at the six displaced points $\mathbf X_0\pm\delta\,\mathbf q_\mu$, where $\mathbf q_\mu$ are the three in-plane internal directions and $\delta=\SI{2e-3}{bohr}$, we compute the SSVQE energies and the $2\times2$ overlap matrix $\mathbf S$ between the states at $\mathbf X_0$ and at the displaced point. Since the orbitals change with the geometry, this overlap includes the overlap matrix between the two sets of active orbitals, which is computed classically. We then replace $\mathbf S$ by the closest orthogonal matrix $\mathbf W$ (polar decomposition) and define the quasi-diabatic matrix
\begin{equation}
\mathbf H^\mathrm d(\mathbf X)=\mathbf W\,\mathrm{diag}(E_1,E_2)\,\mathbf W^\mathrm T .
\label{eq:diab}
\end{equation}
Central differences of Eq.~\eqref{eq:diab} give $\mathbf g$, $\mathbf h$ and the mean gradient through Eq.~\eqref{eq:gh}. The same vectors are used in the steps of Eq.~\eqref{eq:newton}. All the slopes are given in \si{\Ha\per bohr}, for Cartesian displacements without mass weighting.

The loops are ellipses in the branching plane on which the gap of the linear model is constant:
\begin{equation}
\mathbf X_k=\mathbf X_0+\rho\sqrt{\frac{\sigma_2}{\sigma_1}}\cos\phi_k\,\hat{\mathbf x}+\rho\sqrt{\frac{\sigma_1}{\sigma_2}}\sin\phi_k\,\hat{\mathbf y},
\label{eq:loop}
\end{equation}
with $\phi_k=2\pi k/12$ and an expected gap of $2(\sigma_1\sigma_2)^{1/2}\rho$. We use three sizes, $\rho=0.004$, 0.008 and \SI{0.016}{bohr}, and one control loop of the largest size whose center is moved by three semi-axes along $\hat{\mathbf x}$, so that it does not enclose the CI. The classical tests C4 and C5 use the same loops with 16 points.

\section{Results}\label{sec:results}

\subsection{Classical catalogue}\label{sec:catalogue}
Among the eight candidate CIs, five pass all the conditions in Table~\ref{tab:checks}, and are considered to be indeed CIs (Table~\ref{tab:catalogue}). We give the values associated to these conditions in Table~S2 of the supporting information.

\begin{table*}[!t]
\caption{Intersections accepted by the conditions of Table~\ref{tab:checks}. Geometries and energies (relative to $E_\mathrm{ref}$) come from the classical refinement with the states of Table~\ref{tab:sa}. The distance is the shortest distance in the $(R,r)$ plane to the seam of Yarkony.\cite{Yarkony1998}}
\label{tab:catalogue}
\small
\resizebox{\textwidth}{!}{\begin{tabular}{llcccccl}
\toprule
pair ($C_s$) & arrangement & $R$ (\AA) & $r$ (\AA) & $\theta$ (\si{\degree}) & $E$ (eV) & distance (\AA) & literature\\
\midrule
$1\Ap/2\Ap$ ($\Xs/\Bs$) & H--O--H & 0.265 & 2.516 & 0 & 5.05 & 0.11 & Refs.~\citenum{Yarkony1998,DobbynKnowles1997,SnyderMazziotti2011,Vibok2004}\\
$1\Ap/2\Ap$ ($\Xs/\Bs$) & O--H--H & 1.995 & 0.861 & 0 & 5.36 & 0.004 & Refs.~\citenum{Yarkony1998,DobbynKnowles1997,Vibok2004}\\
$1\App/2\App$ ($\As/\Is$) & $C_{2v}$, P8 & 1.588 & 1.783 & 90 & 7.20 & --- & Ref.~\citenum{An2022} (same seam, see text)\\
$1\App/2\App$ ($\As/\Is$) & $C_{2v}$, P7 & 2.199 & 1.583 & 90 & 7.62 & --- & Ref.~\citenum{An2022} (same seam, see text)\\
$2\Ap/3\Ap$ ($\Bs/\Ds$ type) & $C_{2v}$ & 0.815 & 2.803 & 90 & 9.89 & --- & Refs.~\citenum{vanHarrevelt2000a,Vibok2004} (same type)\\
\bottomrule
\end{tabular}}
\end{table*}

The first two are the known $\Xs/\Bs$ intersections. Our O--H--H point is at \SI{0.004}{\angstrom} from the seam tabulated by Yarkony and our H--O--H point at \SI{0.11}{\angstrom}.\cite{Yarkony1998} Snyder and Mazziotti found the H--O--H crossing at $R\approx\SI{0.27}{\angstrom}$ with MCSCF in the same active space (for $r=\SI{2.583}{\angstrom}$ and a larger basis),\cite{SnyderMazziotti2011} close to our \SI{0.265}{\angstrom}. The lowest points of the two seams reported by An \textit{et al.}\ are at 6.02 and \SI{6.66}{eV};\cite{An2022} ours are 1.0 and \SI{1.3}{eV} lower, and the O--H--H point is at longer bonds. At both linear geometries the $1^1\App$ state, the second component of $\Pi$, is degenerate with the pair. This is exact in our calculations at H--O--H (Section~\ref{sec:R4}). At O--H--H we only have the scan, where at the closest grid point $1^1\App$ lies between $1^1\Ap$ and $2^1\Ap$, which are \SI{0.02}{eV} apart.

\begin{figure}[!t]
\centering
\includegraphics[width=\columnwidth]{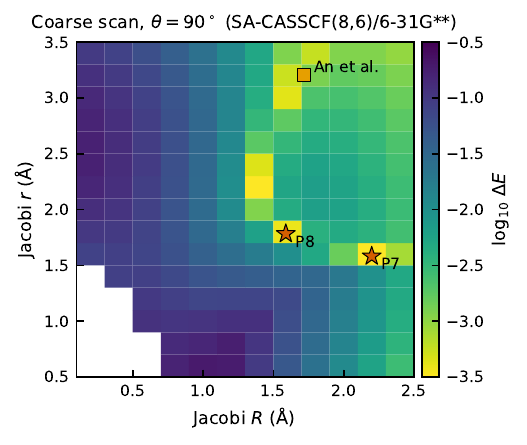}
\caption{Gap $\Delta E=E(2^1\App)-E(1^1\App)$ between the two lowest $^1\App$ states, in hartree, on the coarse scan at $\theta=\SI{90}{\degree}$ (SA-CASSCF(8,6)/6-31G**); the color gives $\log_{10}\Delta E$. The yellow valley is the $1^1B_1/1^1A_2$ crossing. Stars: P7 and P8. Square: lowest $\As/\Is$ point of An \textit{et al.}\cite{An2022} White: geometries not computed (O--H distance below \SI{0.75}{\angstrom}).}
\label{fig:scan}
\end{figure}

P7 and P8 are degeneracies of $1^1\App$ and $2^1\App$ at $\theta=\SI{90}{\degree}$ (Figure~\ref{fig:scan}). In $C_{2v}$ these states are $1^1B_1$ (the $\As$ state) and $1^1A_2$, which correlates with $\Is$.\cite{vanHarrevelt2000a,An2022} They belong to different irreps, so in the $C_{2v}$ plane they cross freely along a line. Out of this plane they are coupled by the antisymmetric stretch. The last accepted point is a $2^1A_1/1^1B_2$ crossing on the $C_{2v}$ line, of the type described by van Harrevelt and van Hemert\cite{vanHarrevelt2000a} and by Vib\'ok \textit{et al.}\cite{Vibok2004} An \textit{et al.}\ report a $\Bs/\Ds$ intersection of the same symmetry at another geometry, where $\Ds$ is a Rydberg state.\cite{An2022} Our valence model has no such state, so we use the name ``$\Bs/\Ds$ type'' for the symmetry only.

Three candidates are not accepted. Two are $2\Ap/3\Ap$ degeneracies near \SI{9.03}{eV} with very small slopes ($\sigma_2<\SI{7e-4}{\Ha\per bohr}$) and another $\Ap$ state closer than \SI{4e-3}{\Ha}; they fail C2, C8, C9 and C11. The third one is a $1\App/2\App$ point at $R=\SI{1.425}{\angstrom}$, $r=\SI{2.201}{\angstrom}$ and \SI{6.97}{eV}. It is degenerate and has two good slopes, but it fails C4, C5 and C10. On the loops the gap stays between 1 and \SI{2}{m\Ha} for the three sizes, and the sign is $+1$. We discuss these three cases in Section~\ref{sec:disc-conditions}.

\subsection{The $B_1/A_2$ seam and the point of An \textit{et al.}}\label{sec:seam}
P7 and P8 are two points of one seam. A walk of twelve steps from P8 to P7 keeps the gap below \SI{7e-7}{\Ha} with $\theta=\SI{90}{\degree}$ at every step. The cone changes along the seam. P7 is sloped ($\sigma_1=0.0203$, $\sigma_2=\SI{0.0155}{\Ha\per bohr}$, $\tau=3.8$) and its third $\App$ state is only \SI{0.015}{\Ha} above, while P8 is peaked ($\sigma_1=0.0640$, $\sigma_2=\SI{0.0156}{\Ha\per bohr}$, $\tau=0.44$) and well isolated. For this reason we take P8 as the representative point for the quantum calculations. Along cuts in $\theta$ through both points, the gap grows linearly with $|\theta-\SI{90}{\degree}|$ (fitted exponents 1.03 and 1.05). A local search in a box of $\pm\SI{0.1}{\angstrom}$ around the two points found no other degeneracy with $\theta\neq\SI{90}{\degree}$.

\begin{figure*}[!t]
\centering
\includegraphics[width=\textwidth]{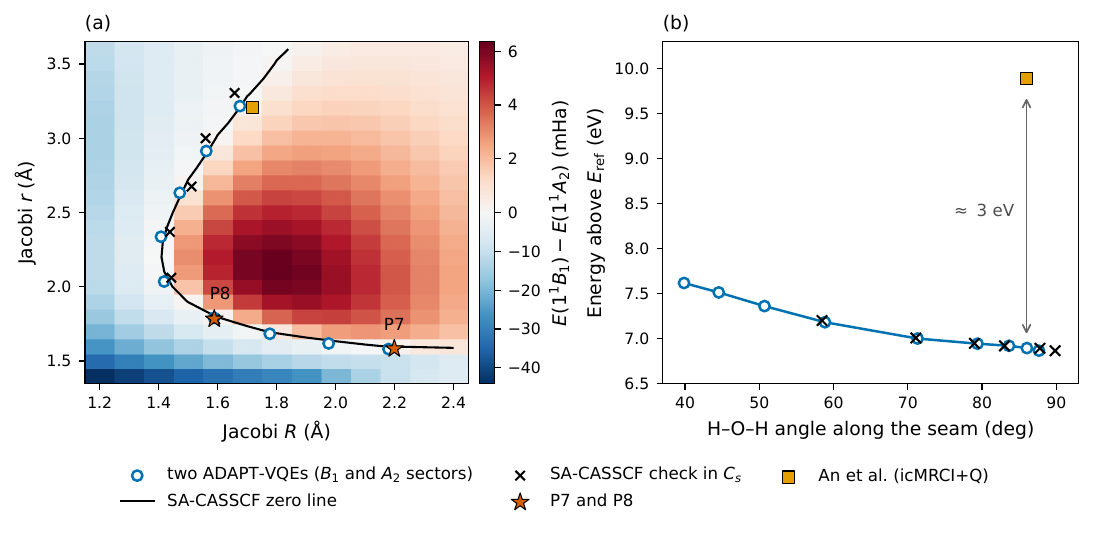}
\caption{The $B_1/A_2$ seam in the $C_{2v}$ plane. (a) Map of $\Delta E=E(1^1B_1)-E(1^1A_2)$ (299 SA-CASSCF points) and its zero line. (b) Energy along the seam. A sector is the set of all the states of one irrep. Circles: points where two ground state ADAPT-VQEs, one in the $B_1$ sector and one in the $A_2$ sector, give the same energy (Section~\ref{sec:R6}). Crosses: points of the seam computed again with SA-CASSCF in $C_s$ symmetry. Stars: P7 and P8. Square: icMRCI+Q result of An \textit{et al.}\cite{An2022} The energies are relative to $E_\mathrm{ref}$, except the one of An \textit{et al.}, which is relative to their own ground state minimum.}
\label{fig:seam}
\end{figure*}

The point of An \textit{et al.}\ ($R_\mathrm{OH}=\SI{2.35}{\angstrom}$, $\angle\mathrm{HOH}=\SI{86}{\degree}$) corresponds to $R=\SI{1.719}{\angstrom}$ and $r=\SI{3.205}{\angstrom}$, far from P8. To see if it belongs to another seam, we computed $\Delta E=E(1^1B_1)-E(1^1A_2)$ on a $C_{2v}$ map of 299 points with a spacing of \SI{0.1}{\angstrom} (Figure~\ref{fig:seam}a). There is a single zero line in the map. It starts at $(R,r)=(2.4,1.59)$\,\AA, goes through P7 and P8, turns near $R=\SI{1.42}{\angstrom}$ and goes up to $r\approx\SI{3.3}{\angstrom}$. Six points of this line were computed again in $C_s$ symmetry and are degenerate within \SI{4e-8}{\Ha}. The degeneracy of the model that is closest to the point of An \textit{et al.}\ is at $R=\SI{1.642}{\angstrom}$, $r=\SI{3.257}{\angstrom}$ ($R_\mathrm{OH}=\SI{2.31}{\angstrom}$, $\angle\mathrm{HOH}=\SI{89.5}{\degree}$), at a distance of \SI{0.09}{\angstrom}. So the seam of our model reaches the region of their intersection, and both have the same $B_1/A_2$ symmetry. In this stretched region, however, the two states are almost degenerate everywhere (the gap at the geometry of An \textit{et al.}\ is only \SI{1}{m\Ha}), and the position of the zero line is sensitive to small changes of the model.

The energy decreases along the seam, from \SI{7.62}{eV} at P7 to \SI{7.20}{eV} at P8 and \SI{6.86}{eV} at the stretched end (Figure~\ref{fig:seam}b). P8 is therefore not a minimum of the seam. The lowest part is the stretched end, at $R_\mathrm{OH}\approx\SI{2.3}{\angstrom}$ and $\angle\mathrm{HOH}\approx88$--\SI{90}{\degree}, close to the lowest point of An \textit{et al.} Our energy there is \SI{3.0}{eV} below their 9.86--\SI{9.92}{eV}. We explain this difference in Section~\ref{sec:disc-model}.

\subsection{Locating the four intersections with the ADAPT-SSVQE}
We now start from the classical geometries and apply four steps of Eq.~\eqref{eq:newton}, where the gap, $\mathbf g$ and $\mathbf h$ all come from the SSVQE energies and overlaps (Section~\ref{sec:diab}). The point with the smallest gap is kept. The final gaps are below \SI{6e-8}{\Ha}, and the SSVQE energies agree with the exact diagonalization of the same Hamiltonian within \SI{2.4e-10}{\Ha} (Table~\ref{tab:R1}). The coordinates $R$ and $r$ move by less than \SI{0.01}{\angstrom} from the classical ones, which is the effect of the different state average. The O--H--H point is now at \SI{0.001}{\angstrom} from the seam of Yarkony and the H--O--H point at \SI{0.12}{\angstrom}.\cite{Yarkony1998}

The energies agree with Table~\ref{tab:catalogue} within \SI{0.02}{eV}, except at H--O--H, where we find \SI{4.63}{eV} instead of \SI{5.05}{eV}. This difference also comes from the state average and not from the geometry. At the same starting geometry, the two-state average gives \SI{4.65}{eV} for the mean energy of the pair and the three-state average gives \SI{5.05}{eV}.

\begin{table*}[!t]
\caption{CIs located with the ADAPT-SSVQE. $E$: energy relative to $E_\mathrm{ref}$; error: largest deviation from the exact diagonalization of the same Hamiltonian; generators: size of the ADAPT circuit at the final geometry; SA-OO-VQE: largest difference between SA-OO-VQE and classical SA-CASSCF at the starting geometry.}
\label{tab:R1}
\small
\resizebox{\textwidth}{!}{\begin{tabular}{lccccccc}
\toprule
CI & $R$, $r$ (\AA); $\theta$ (\si{\degree}) & references & $E$ (eV) & gap ($\Ha$) & error ($\Ha$) & generators & SA-OO-VQE ($\Ha$)\\
\midrule
$\Xs/\Bs$ H--O--H & 0.2558, 2.5067; 0 & 2 & 4.63 & \num{5.8e-8} & \num{2.4e-12} & 137 & \num{1.7e-7}\\
$\Xs/\Bs$ O--H--H & 1.9944, 0.8635; 0 & 2 & 5.35 & \num{2.7e-9} & \num{2.4e-10} & 81 & \num{9.2e-8}\\
$\As/\Is$ (P8) & 1.5910, 1.7879; 90 & 2 & 7.18 & \num{1.8e-9} & \num{4.1e-12} & 56 & \num{3.5e-10}\\
$\Bs/\Ds$ type & 0.8244, 2.8047; 90 & 4 & 9.89 & \num{1.3e-8} & \num{5.3e-12} & 192 & \num{1.3e-7}\\
\bottomrule
\end{tabular}}
\end{table*}

For the $\Bs/\Ds$ pair the SSVQE uses four reference states for three states, and the fourth one is necessary. With the three lowest CSFs, the circuit converges at this geometry with a variance of \SI{e-10}{\Ha^2}, but its third state is \SI{0.19}{\Ha} too high. The reason is the $C_{2v}$ symmetry. The three states that we want are two $A_1$ states and one $B_2$ state, while the three lowest CSFs are one $A_1$ and two $B_2$. On the $C_{2v}$ line no selected generator mixes the two symmetries, so the solver finds the second $B_2$ state instead of the second $A_1$ state. The fourth CSF is of $A_1$ symmetry and solves the problem.

\subsection{Branching planes}\label{sec:R3}
Table~\ref{tab:cone} compares the cone parameters obtained from the SSVQE energies and overlaps with the analytic SA-CASSCF gradients and couplings at the same geometries. The slopes $\sigma_1$ and $\sigma_2$ agree within 0.3\,\% for the four CIs. The tilt $\tau$ and the asymmetry $\Delta_{gh}$ agree within 0.4\,\%, with two exceptions where the quantity itself is small: $\tau$ at $\Bs/\Ds$ ($6.8\times10^{-4}$ against $7.2\times10^{-4}$) and $\Delta_{gh}$ at H--O--H (0.061 against 0.063).

The four cones are quite different. The slopes cover a factor of 26, from $\sigma_2=0.0051$ at O--H--H to $\sigma_1=\SI{0.135}{\Ha\per bohr}$ at H--O--H. The H--O--H cone is almost circular ($\sigma_1/\sigma_2=1.06$) and peaked ($\tau=0.06$). The $\As/\Is$ cone is strongly elliptic ($\sigma_1/\sigma_2=4.4$) and peaked ($\tau=0.48$), the $\Bs/\Ds$ cone is vertical ($\tau\approx0$), and the O--H--H cone is strongly sloped ($\tau=14.5$).

The size of the circuit also changes around the $\Bs/\Ds$ point. It keeps 192 generators when the displacement stays in the $C_{2v}$ plane, and it grows to 283 when the displacement of \SI{2e-3}{bohr} breaks this symmetry.

\begin{table*}[!t]
\caption{Cone parameters from the SSVQE energies and overlaps and from the analytic SA-CASSCF gradients and couplings, at the geometries of Table~\ref{tab:R1} (slopes in \si{\Ha\per bohr}).}
\label{tab:cone}
\small
\centering
\begin{tabular}{lcccccccc}
\toprule
CI & \multicolumn{2}{c}{$\sigma_1$} & \multicolumn{2}{c}{$\sigma_2$} & \multicolumn{2}{c}{$\tau$} & \multicolumn{2}{c}{$\Delta_{gh}$}\\
 & SSVQE & analytic & SSVQE & analytic & SSVQE & analytic & SSVQE & analytic\\
\midrule
$\Xs/\Bs$ H--O--H & 0.13460 & 0.13479 & 0.12659 & 0.12660 & 0.0568 & 0.0568 & 0.0613 & 0.0626\\
$\Xs/\Bs$ O--H--H & 0.01686 & 0.01689 & 0.00514 & 0.00515 & 14.51 & 14.46 & 0.8301 & 0.8300\\
$\As/\Is$ (P8) & 0.06480 & 0.06481 & 0.01469 & 0.01469 & 0.480 & 0.481 & 0.9023 & 0.9023\\
$\Bs/\Ds$ type & 0.08018 & 0.08022 & 0.03221 & 0.03230 & 0.00068 & 0.00072 & 0.7221 & 0.7210\\
\bottomrule
\end{tabular}
\end{table*}

\subsection{Geometric phases}
On the twelve loops that enclose a CI, both states change sign ($\gamma_C=\pi$) and the mixing angle changes by $\pi$ (Table~\ref{tab:berry}). On the four control loops the sign is $+1$ and the mixing angle comes back to its initial value (Figure~S1). The overlaps between consecutive points are at least 0.964, so the states are followed without ambiguity. All the loop points pass the variance test except two (one on the middle H--O--H loop and one on the O--H--H control loop), where the variance is 1.2 and 4.1 times the threshold, with no visible effect on the signs or on the gaps.

\begin{figure*}[!t]
\centering
\includegraphics[width=\textwidth]{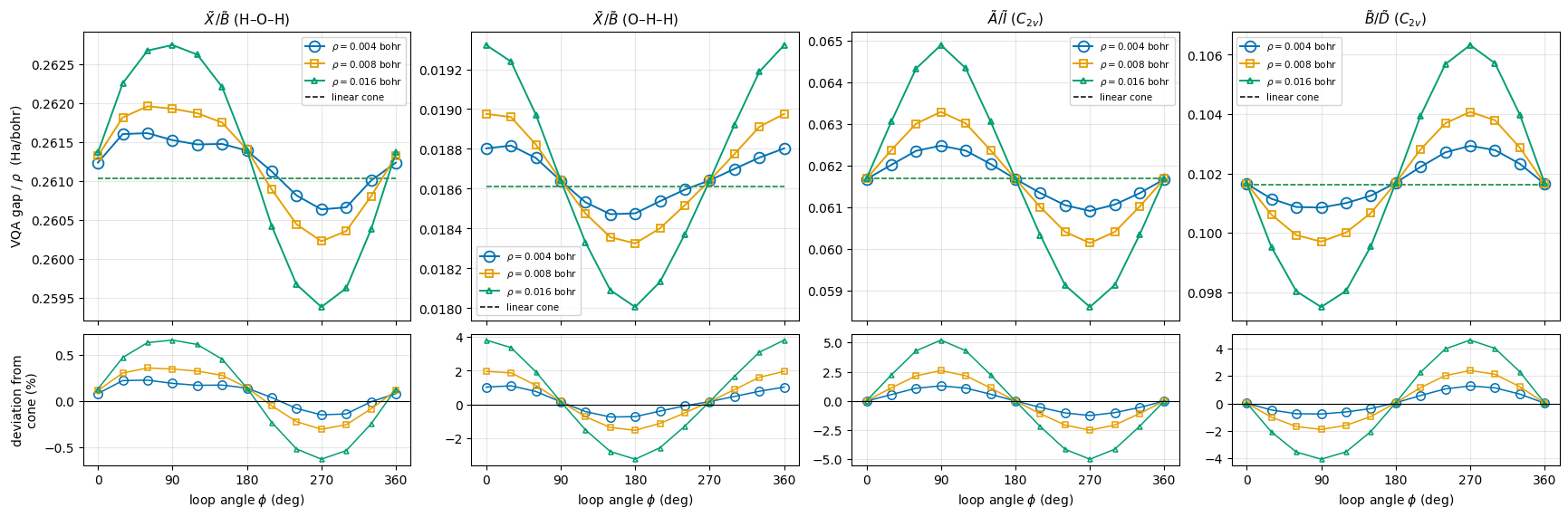}
\caption{ADAPT-SSVQE gap along the loops of Eq.~\eqref{eq:loop}, divided by the loop size $\rho$, as a function of the loop angle (circles, squares and triangles for $\rho=0.004$, 0.008 and \SI{0.016}{bohr}). Top: ADAPT-SSVQE values (solid) and linear model (dashed). Bottom: relative deviation from the linear model. From left to right: $\Xs/\Bs$ H--O--H, $\Xs/\Bs$ O--H--H, $\As/\Is$ and $\Bs/\Ds$.}
\label{fig:loops}
\end{figure*}

The loops also test the shape of the cone. The gap divided by $\rho$ stays close to the linear value $2(\sigma_1\sigma_2)^{1/2}$ on every loop (Figure~\ref{fig:loops}). The rms deviation is 0.1--0.9\,\% on the smallest loops and 0.5--3.4\,\% on the largest ones. It roughly doubles when the loop size doubles and it changes sign every half turn, which is the behavior of the quadratic terms of Eq.~\eqref{eq:hd}. An error in the slopes would give a deviation that does not depend on $\rho$. The gap is therefore linear in $\rho$ with the slopes of Table~\ref{tab:cone}, as required for a conical contact.

For the $\Xs/\Bs$ intersections, our result agrees with the phases close to $\pi$ obtained by Vib\'ok \textit{et al.}\ from the nonadiabatic couplings on much larger loops, and also with their result for the $2^1\Ap/3^1\Ap$ crossing in $C_{2v}$.\cite{Vibok2004} For the $\As/\Is$ seam we did not find a previous calculation of the geometric phase.

\begin{table}[!t]
\caption{Geometric phase from the SSVQE overlaps: signs of the (lower, upper) state on the three enclosing loops and on the control loop, and rms deviation of the gap from the linear cone on the smallest and largest loops.}
\label{tab:berry}
\centering\footnotesize\setlength{\tabcolsep}{3pt}
\begin{tabular}{lccc}
\toprule
CI & enclosing & control & rms dev.\ (\%)\\
\midrule
$\Xs/\Bs$ H--O--H & $(-1,-1)\times3$ & $(+1,+1)$ & 0.14 / 0.47\\
$\Xs/\Bs$ O--H--H & $(-1,-1)\times3$ & $(+1,+1)$ & 0.66 / 2.4\\
$\As/\Is$ & $(-1,-1)\times3$ & $(+1,+1)$ & 0.87 / 3.4\\
$\Bs/\Ds$ type & $(-1,-1)\times3$ & $(+1,+1)$ & 0.84 / 3.1\\
\bottomrule
\end{tabular}
\end{table}

\subsection{The three-state point at linear H--O--H}\label{sec:R4}
\begin{figure}[!t]
\centering
\includegraphics[width=\columnwidth]{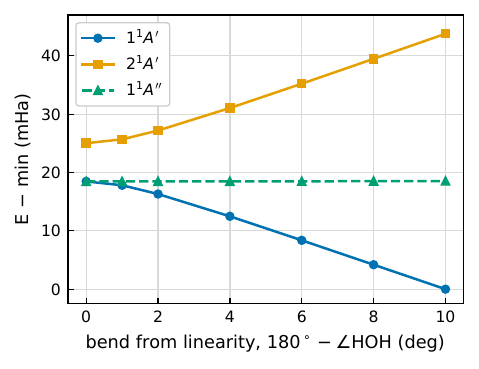}
\caption{Energies of $1^1\Ap$ and $2^1\Ap$ (ADAPT-SSVQE with two references) and of $1^1\App$ (ADAPT-VQE with one reference) along a bend from linear H--O--H, computed in each symmetry sector (relative to the lowest value).}
\label{fig:threefold}
\end{figure}

At linear H--O--H three states meet. The states $1^1\Ap$ and $1^1\App$ are the two components of the $\Pi$ state, and $2^1\Ap$ is the $\Sigma^+$ state.\cite{DobbynKnowles1997,vanHarrevelt2000a} What happens if the symmetry is not used? To answer, we take common orbitals averaged over two $\Ap$ and one $\App$ states, so that all the solvers see the same Hamiltonian, and we bend the molecule at the bond lengths of the H--O--H CI of Table~\ref{tab:R1} (Figure~\ref{fig:threefold}). At \SI{180}{\degree} the two $\Pi$ components are exactly degenerate and $\Sigma^+$ is \SI{6.6}{m\Ha} above, because with this state average the three-state point is slightly displaced. When the molecule bends by \SI{10}{\degree}, $1^1\Ap$ goes down by \SI{18.5}{m\Ha} and $2^1\Ap$ goes up by \SI{18.8}{m\Ha}, but $1^1\App$ moves by only \SI{0.07}{m\Ha}.

The two lowest singlets near linearity are therefore $1^1\Ap$ and $1^1\App$. An SSVQE for the two lowest singlets, with all the generators, no symmetry restriction and one extra reference, finds exactly this pair at every angle. Its states have different symmetries, so their coupling in the molecular plane is zero. At $\angle\mathrm{HOH}=\SI{178}{\degree}$ we obtain $\sigma_2=\SI{4e-12}{\Ha\per bohr}$, which means no cone. The $\Ap$ pair at the same geometry and with the same orbitals gives $\sigma_1=0.137$ and $\sigma_2=\SI{0.124}{\Ha\per bohr}$. We did this test at H--O--H only. The O--H--H point has the same $\Sigma^+/\Pi$ structure, so we expect the same behavior there.

\subsection{Comparison with VQD}\label{sec:R5}
\begin{figure*}[!t]
\centering
\includegraphics[width=\textwidth]{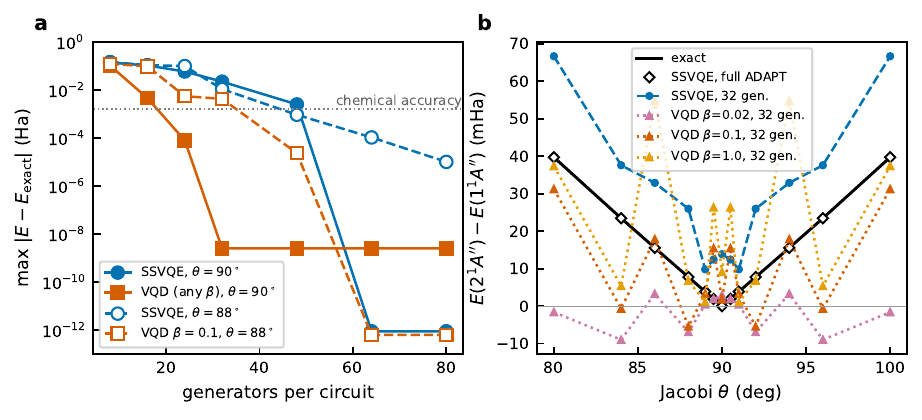}
\caption{(a) Largest energy error as a function of the number of generators per circuit, at the $\As/\Is$ CI ($\theta=\SI{90}{\degree}$) and at $\theta=\SI{88}{\degree}$, for SSVQE (one circuit) and VQD (one circuit per state). (b) Gap across the $\As/\Is$ CI with circuits truncated at 32 generators.}
\label{fig:vqd}
\end{figure*}

We compare the two methods at the $\As/\Is$ CI, with the same pool of generators (Figure~\ref{fig:vqd}). When the circuits are large enough, both reach the accuracy of the exact diagonalization. At the CI ($\theta=\SI{90}{\degree}$), VQD reaches chemical accuracy with 24 generators per circuit and \SI{2.5e-9}{\Ha} with 32, while the SSVQE circuit still has an error of \SI{2.5}{m\Ha} with 48 generators and converges with 64. However, VQD uses one circuit per state, so the total number of generators is the same, $2\times32$ against 64. Moreover, at \SI{90}{\degree} the two states have different $C_{2v}$ symmetries, so the two VQD calculations are almost independent and the three values of $\beta$ give the same result. At $\theta=\SI{88}{\degree}$, where the states have the same symmetry, both methods need 48 generators per circuit to reach chemical accuracy.

The problems of VQD appear when the circuits are truncated. In Figure~\ref{fig:vqd}b the circuits are limited to 32 generators and rebuilt at every angle. The truncated lower state is not stable. At the same geometry, the same budget gave an error of \SI{2.5e-9}{\Ha} in one run and \SI{1.3}{m\Ha} in another one, where the active orbitals had a different rotation. The excited state inherits this error through the penalty term of Eq.~\eqref{eq:vqd}, and it can fall below the lower state. The computed gap is negative at 80, 84 and \SI{88}{\degree} for $\beta=\SI{0.02}{\Ha}$ and at 84 and \SI{88}{\degree} for $\beta=\SI{0.1}{\Ha}$. With the same budget the single SSVQE circuit is also far from converged, with errors of 22--\SI{41}{m\Ha}. The converged SSVQE follows the exact gap at every angle and closes it to \SI{2e-8}{\Ha} at \SI{90}{\degree}. A symmetry-blind two-state calculation cannot see this CI at all, because the two lowest singlets are the $\Ap$ ground state and $1^1\App$, separated by more than \SI{0.03}{\Ha}.

\subsection{Tracing the seam with two ground state VQEs}\label{sec:R6}
On the $C_{2v}$ line the two states are the lowest singlets of the $B_1$ and $A_2$ sectors. The seam can then be traced with two ground state VQEs, one per sector, as Zhao \textit{et al.}\ did for ethylene and \ce{H3}.\cite{Zhao2024} We use orbitals averaged over $1B_1+1A_2$ in exact $C_{2v}$ symmetry, and for nine points of the classical seam we search the zero of $E_{B_1}-E_{A_2}$ along the normal to the seam. The nine VQE points go from $\angle\mathrm{HOH}=\SI{40}{\degree}$ to \SI{87.7}{\degree} (circles in Figure~\ref{fig:seam}a) and coincide with the roots obtained by exact diagonalization within \SI{e-10}{\angstrom}. The last point ($R=\SI{1.675}{\angstrom}$, $r=\SI{3.217}{\angstrom}$, \SI{6.86}{eV}) is \SI{0.045}{\angstrom} from the point of An \textit{et al.} This simple approach works only on the $C_{2v}$ line. Outside it, both states are $\App$ and a method for excited states is necessary.

\subsection{Quantum subspace expansion}\label{sec:R7}
\begin{figure*}[!t]
\centering
\includegraphics[width=\textwidth]{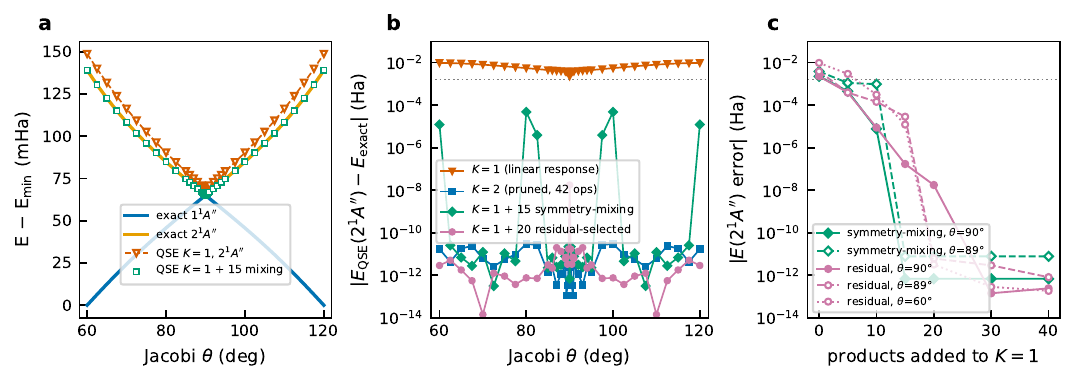}
\caption{QSE from the $1^1\App$ reference along the $\theta$ cut through P8 (mirrored about \SI{90}{\degree}). (a) Exact energies (lines), $K=1$ and variant A for the second state. (b) Error of $E(2^1\App)$ for $K=1$, $K=2$ and variants A and B; dashed line: chemical accuracy. (c) Error at $\theta=89$, 90 and \SI{60}{\degree} as a function of the number of added products.}
\label{fig:qse}
\end{figure*}

The QSE was tested along a cut in $\theta$ through P8 (19 angles between 60 and \SI{90}{\degree}), with orbitals averaged over three $\App$ states (Figure~\ref{fig:qse} and Table~\ref{tab:qse}). The lower state is exact in all cases, because the reference itself belongs to the subspace. The $K=1$ expansion spans 25 of the 40 singlet $\App$ states and places the second state 2.3--\SI{9.7}{m\Ha} too high. At \SI{90}{\degree} it gives a gap of \SI{2.3}{m\Ha} instead of zero, so the linear response level does not reproduce the CI. The $K=1$ set does contain operators of $B_2$ symmetry, but they are not enough to build the $A_2$ partner from the $B_1$ reference. The $K=2$ expansion is exact within \SI{3e-11}{\Ha}. This is expected, because after removing the linear dependencies it spans the 40 states of the sector and is equivalent to a full diagonalization.

A few products of $B_2$ symmetry are enough to repair $K=1$. Variant A is exact ($<\SI{3e-11}{\Ha}$) between 85 and \SI{90}{\degree}, where the $C_{2v}$ labels of the orbitals are clear. Below \SI{85}{\degree} it uses the residual selection, and the error reaches at most \SI{5e-5}{\Ha}. Variant B gives errors below \SI{2e-8}{\Ha} on the whole cut, and at the CI all the products that it selects have $B_2$ symmetry. With variant A at \SI{90}{\degree} the error is \SI{8e-6}{\Ha} with 10 products and \SI{7e-13}{\Ha} with 15 (Figure~\ref{fig:qse}c). The two variants do not reduce the number of RDM elements compared with $K=2$ in this small active space (Table~\ref{tab:qse}). Their interest is to show which operators are necessary.

\begin{table}[!t]
\caption{QSE along the $\theta$ cut through P8: number of operators, highest RDM order, number of distinct RDM elements (mean over the cut), largest error of $E(2^1\App)$ and error at \SI{90}{\degree} (in Ha).}
\label{tab:qse}
\centering\footnotesize\setlength{\tabcolsep}{2.5pt}
\begin{tabular}{lccccc}
\toprule
QSE & ops & RDM & elements & max err. & err. \SI{90}{\degree} \\
\midrule
$K=1$ & 27 & 4 & 44\,623 & \num{9.7e-3} & \num{2.3e-3}\\
$K=2$ (pruned) & 42 & 6 & 184\,435 & \num{3.0e-11} & \num{1.2e-11}\\
$K=1$ + 15 $B_2$ (A) & 42 & 6 & 318\,019 & \num{4.8e-5} & \num{6.8e-13}\\
$K=1$ + 20 resid.\ (B) & 47 & 6 & 457\,788 & \num{1.8e-8} & \num{1.8e-8}\\
\bottomrule
\end{tabular}
\end{table}

\section{Discussion}\label{sec:discussion}

\subsection{Why the conditions are needed}\label{sec:disc-conditions}
The three candidates that we did not accept show why the gap alone is not enough. The two $2\Ap/3\Ap$ points have gaps of about \SI{5e-8}{\Ha}, as small as those of the accepted CIs. They even show a linear opening and a Berry phase of $\pi$ on the small loops. But their smaller slope is at least seven times below the smallest slope of the accepted points, another state of the same irrep is very close, and both lie at the energy of O($^1D$)+H+H in this model. When the atoms are far apart, the energy hardly changes with the geometry, and the five components of the $^1D$ state of the free oxygen atom make several molecular states degenerate. These points are therefore degeneracies of the fragments, and C2, C8 and C9 reject them.

The $1\App/2\App$ point is a different case. It fails C4, C5 and C10, but it lies on the $B_1/A_2$ line of Figure~\ref{fig:seam}, between two points where the degeneracy is confirmed. In this part of the line the SA-CASSCF equations have two solutions with close energies, and on one of the loops the gap jumps back to the value of the linear cone at a single point. We think that the loops switch between the two solutions, and that the test is inconclusive there. To be safe, we do not count this point as verified. The conditions therefore also detect problems of the electronic structure model, which a converged search does not reveal.

The same remark holds on the quantum side. At linear H--O--H, a two-state calculation without symmetry follows the two components of the $\Pi$ state. Their gap is small near linearity but their coupling is zero, so C2 fails at once. The pair of states must be selected by symmetry before any two-state analysis, as was done in the classical studies.\cite{DobbynKnowles1997,vanHarrevelt2000b} For the SSVQE points we evaluated C1, C2, C4, C5 and C7, which need only energies, overlaps and the spin.

\subsection{What the valence model can and cannot describe}\label{sec:disc-model}
The valence CAS(8,6) model gives good positions for the intersections of water, as the comparison with the seams of Yarkony shows. The energies are less good. They are too low by about \SI{1}{eV} at the linear intersections and by \SI{3}{eV} at the stretched end of the $B_1/A_2$ seam. The scan explains the larger error. For O--H distances of 2.6--\SI{2.9}{\angstrom} the lowest states of the model are almost degenerate at \SI{6.8}{eV}, which is the energy of O($^3P$)+H+H in the model, whereas the experimental value is about \SI{10.1}{eV}.\cite{vanHarrevelt2000a} The model thus underestimates the atomization energy by about \SI{3}{eV}. Two effects contribute. The average over seven states raises the ground state at equilibrium by \SI{1.4}{eV} compared with a CASSCF calculation for this state alone. The atomization energy obtained with this state-specific CASSCF is \SI{8.2}{eV}, so the remaining \SI{1.9}{eV} come mainly from the missing dynamic correlation. Relative to the three-atom limit, the end of our seam is less than \SI{0.1}{eV} above it, and the point of An \textit{et al.}\ is within about \SI{0.2}{eV} of the experimental limit. The vertical excitation energies agree within \SI{0.2}{eV} (\SI{7.80}{eV} against \SI{7.62}{eV}\cite{An2022}), so the error grows with the stretching of the bonds. The Rydberg character that An \textit{et al.} give for both states at the equilibrium geometry cannot be described here. A quantitative energy of the $\As/\Is$ seam therefore needs dynamic correlation, and the effect of the Rydberg orbitals in the stretched region remains to be tested.\cite{DobbynKnowles1997,An2022}

The energies also depend on the state average. At H--O--H the three-state average gives an energy \SI{0.4}{eV} higher than the two-state average, because the third $\Ap$ state is \SI{0.30}{\Ha} above the pair and the orbitals must also describe it. The position of the CI changes by less than \SI{0.01}{\angstrom}.

\subsection{Lessons for the quantum algorithms}
Once the circuit is converged, the ADAPT-SSVQE is exact for all practical purposes, and the cone parameters and the Berry phases follow from energies and overlaps only. The failures that we met all have an identified origin. The first one is the choice of the states, discussed above for the linear point. The second one is the number and the symmetry of the reference states. At the $\Bs/\Ds$ point, three references give a converged result with a small variance that is nevertheless wrong for one state. The variance only shows that a state is an eigenstate, and not that it is the one we want. An extra reference is a cheap protection against this error.

The next one is VQD with truncated circuits. Its excited state depends on the accuracy of the lower state through the penalty, and the two states can even change order. The advantage of the SSVQE is not a shorter circuit, since the two methods need about the same number of generators. Its two states are orthogonal by construction, there is no penalty to tune, and the error of the lower state does not propagate to the upper one. This agrees with Wang \textit{et al.}, who attributed the lower accuracy of VQD at the cytosine CI to its dependence on the lower states.\cite{Wang2025cytosine}

The last one is the operator set. A generator of $B_2$ symmetry has a zero ADAPT gradient on the $C_{2v}$ line and is selected only after the symmetry is broken, which is why the $\Bs/\Ds$ circuit grows when the geometry leaves this line. In the same way, the QSE needs products of $B_2$ symmetry to connect the $B_1$ reference to its $A_2$ partner. In both cases the high symmetry point hides the operators that are needed around it.

\subsection{Cost and limitations}
The estimates of Appendix~\ref{app:res} show that these calculations are not possible on current devices. The converged circuits need between 7\,500 and 32\,500 CNOT gates. The Berry phase is cheap to sample, since ten shots per overlap are enough to get all the signs right, in line with the argument of Koridon \textit{et al.}\ that this quantity is robust because it is discrete.\cite{Koridon2024} The slopes of the cone are expensive, because the finite differences divide the noise of the energies by a small step.

This work has several limitations. All the quantum calculations are noiseless, and the noise enters only through the shot model of Appendix~\ref{app:res}. The orbitals are optimized classically. The eleven conditions were all evaluated for the classical candidates, but only five of them for the ADAPT-SSVQE points. The finite difference step was tested for three of the four CIs only: with steps of 1, 2 and \SI{4e-3}{bohr}, the slopes at the two linear points and at P8 stay within 1.2\,\% of the analytic values. The search for another $\App/\App$ seam outside the $C_{2v}$ plane was only local. Finally, the path of the $B_1/A_2$ seam should be confirmed with multireference calculations including Rydberg orbitals, for example on the surfaces of Peng \textit{et al.}\cite{Peng2021}

\section{Conclusion}\label{sec:conclusion}
In this work, we studied the conical intersections of the water molecule with variational quantum algorithms, in a CAS(8,6)/6-31G** model with 12 qubits. We started from a classical SA-CASSCF scan of 928 geometries over the three internal coordinates. The eight candidates that it gave were tested with eleven numerical conditions, made of five defining properties of a two-state CI, four checks of the two-state model and two tests of robustness. This step is necessary for rigor. All eight points have a vanishing gap, but only five of them pass. Two others are degeneracies of the separated atoms, which the gap alone would have accepted, and for the last one the test is inconclusive because the SA-CASSCF equations have two close solutions there.

The accepted points are the two linear $\Xs/\Bs$ intersections, a $2^1\Ap/3^1\Ap$ crossing in the $C_{2v}$ plane, and two points of the $1^1B_1/1^1A_2$ seam. The linear O--H--H and H--O--H points are at 0.004 and \SI{0.11}{\angstrom} from the seams of Yarkony. The $B_1/A_2$ seam is one continuous line on a map of 299 points. Its cone changes from sloped to peaked, its energy decreases from 7.62 to \SI{6.86}{eV}, and its stretched end is at \SI{0.09}{\angstrom} from the point of An \textit{et al.} The energy is \SI{3}{eV} lower than theirs, mostly because our model underestimates the atomization energy by about the same amount.

We then located four intersections with an adaptive SSVQE that conserves the spin and the symmetry, using only energies and overlaps. The gaps close to less than \SI{6e-8}{\Ha}, and the energies agree with the exact diagonalization within \SI{2.4e-10}{\Ha}. The two slopes of each cone agree with the analytic values within 0.3\,\%. Both states of each pair have a Berry phase of $\pi$ on the twelve loops around the intersections and zero on the four control loops, and the gap on the smallest loops follows the linear cone within 1\,\%.

Compared with the literature, the new points of this work are the following: To our knowledge, previous studies of CIs with quantum algorithms\cite{Yalouz2021,Omiya2022,WangMazziotti2024,Zhao2024,Koridon2024,Wang2025cytosine} did not test each intersection with a fixed list of conditions, and in our own previous work\cite{Belaloui2026} the evidence was the gap alone. The $\As/\Is$ intersection of water was known from a single point,\cite{An2022} and here we follow it as a seam and give its slopes, its tilt and its geometric phase. The branching vectors were obtained classically in Ref.~\citenum{Wang2025cytosine} and from analytic derivatives in Ref.~\citenum{Omiya2022}, and here they come from the same energies and overlaps that locate the intersection. The method of Koridon \textit{et al.}\cite{Koridon2024} gives the Berry phase of the ground state, while the SSVQE gives the phase of both states of a pair, also when both are excited states. The two linear intersections and the type of the $2^1\Ap/3^1\Ap$ crossing were already known, and they serve as a validation of the model and of the method.

We also found when a method that should be exact misses the intersection. At linear H--O--H, a two-state calculation without symmetry follows the two $\Pi$ components and sees no cone. At the $\Bs/\Ds$ point, an SSVQE with only three references converges to a wrong third state because of the $C_{2v}$ symmetry, and the variance test does not detect it. VQD with truncated circuits depends on the penalty and on the accuracy of the lower state, and it can even invert the two states. The QSE at the linear response level leaves a gap of \SI{2.3}{m\Ha} at the $\As/\Is$ intersection, until 15 products of $B_2$ symmetry are added. For the measurements, ten shots per overlap are enough for the Berry phase, while the slopes of the cone need more than $10^{10}$ shots per energy.

The next steps are calculations with dynamic correlation, which are needed for the energy of the $\As/\Is$ seam, and larger active spaces with Rydberg orbitals, which are important for the excited states near the equilibrium geometry,\cite{DobbynKnowles1997,An2022} analytic couplings from the SSVQE instead of finite differences, and a test of the Berry phase loop on a real device with shallower circuits.

\section*{Acknowledgments}
This document has been produced with the financial assistance of the European Union (Grant no.\ DCI-PANAF/2020/420-028), through the African Research Initiative for Scientific Excellence (ARISE), pilot program. ARISE is implemented by the African Academy of Sciences with support from the European Commission and the African Union Commission. We express our deepest gratitude to the Algerian Ministry of Higher Education and Scientific Research (MESRS) and the General Directorate for Scientific Research and Technological Development (DGRSDT) for their financial support.

\appendix
\section{Resource estimation}\label{app:res}
\paragraph{Measurement model.} We assume that each Pauli string of $\hat H=\sum_jc_jP_j$ is measured separately with an optimal distribution of the shots.\cite{Rubin2018} The standard deviation of an energy obtained with $N$ shots is then $A/\sqrt N$ with $A=\sum_j|c_j|(1-\braket{P_j}^2)^{1/2}$. An overlap $S$ measured with a Hadamard test\cite{Koridon2024} has a standard deviation $[(1-S^2)/N]^{1/2}$. Resolving a gap $\Delta$ at three standard deviations needs $N=9(A_I+A_J)^2/\Delta^2$ shots. As a lower bound we also consider an ideal measurement of $\hat H$ itself, with standard deviation $(\mathrm{Var}\,\hat H/N)^{1/2}$, which is almost zero for our converged states. The model has no gate noise, no readout noise and no grouping of commuting strings.

\paragraph{Circuits.} Each generator was written as a product of Pauli rotations (one first-order Trotter step) and the circuit was transpiled with Qiskit\cite{Qiskit2024} to the gates CX, RZ, SX and X with all-to-all connectivity (Table~\ref{tab:res}). One Trotter step per generator is not exact, because the Pauli strings of a double excitation do not all commute. With the angles optimized for the exact generators, the fidelity of the compiled circuit is between 0.967 and 0.9999, and the energy error of the first state is between \SI{5e-5}{\Ha} (H--O--H) and \SI{2.1e-2}{\Ha} ($\As/\Is$). On a device the angles would therefore have to be optimized again in the compiled circuit. We did not compute $\langle\hat S^2\rangle$ of the compiled states, which may not be exactly zero.

\begin{figure}[!t]
\centering
\includegraphics[width=\columnwidth]{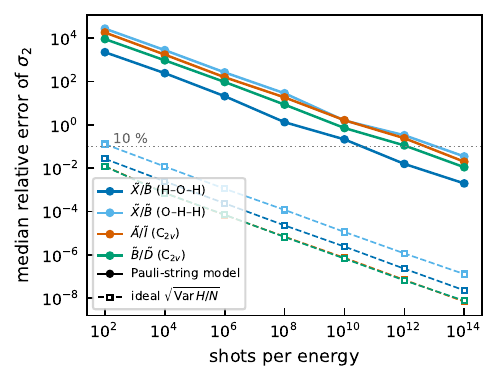}
\caption{Median relative error of $\sigma_2$ obtained from finite differences of noisy energies and overlaps, as a function of the number of shots per energy: Pauli strings measured separately (solid) and ideal measurement of $\hat H$ (dashed).}
\label{fig:shots}
\end{figure}

\paragraph{Shots.} In our shot model, the signs of the smallest loop and of the control loop were correct in all the 2000 samples and for the four CIs with only 10 shots per overlap. In contrast, resolving the gap on the smallest loop needs $10^{10}$--$10^{12}$ shots. Obtaining $\sigma_2$ within 10\,\% from finite differences needs between about $5\times10^{10}$ (H--O--H) and $10^{13}$ (O--H--H) shots per energy when the Pauli strings are measured separately, against less than 200 for an ideal measurement of $\hat H$ (Figure~\ref{fig:shots}). The reason is that the finite difference divides the noise of the energy by $2\delta=\SI{4e-3}{bohr}$. These numbers count the sampling only. The Hadamard test needs controlled state preparations, which are not included in the CNOT counts.

\begin{table}[!htb]
\caption{Circuit and measurement resources (12 qubits). The circuits are the converged ADAPT circuits at the starting geometries (at the final H--O--H geometry the circuit has 137 generators instead of 88). CNOT: after transpilation; fidelity: one Trotter step per generator against the exact generators; strings: Pauli strings of $\hat H$; $N_\mathrm{gap}$: total shots to resolve the gap of the smallest loop. In all cases, 10 shots per overlap are enough for the Berry phase.}
\label{tab:res}
\centering
\resizebox{\columnwidth}{!}{%
\begin{tabular}{lccccc}
\toprule
CI & generators & CNOT & fidelity & strings & $N_\mathrm{gap}$\\
\midrule
$\Xs/\Bs$ H--O--H & 88 & 13\,956 & 0.99993 & 982 & \num{8.3e9}\\
$\Xs/\Bs$ O--H--H & 81 & 12\,804 & 0.99949 & 882 & \num{1.7e12}\\
$\As/\Is$ & 56 & 7\,524 & 0.967 & 954 & \num{2.2e11}\\
$\Bs/\Ds$ type & 192 & 32\,456 & 0.9967 & 1038 & \num{1.0e11}\\
\bottomrule
\end{tabular}}
\end{table}

\section*{Supporting Information}
Table S1: SSVQE variants and optimizers at P8. Table S2: values of the verification conditions for the eight classical candidates. Figure S1: mixing angle around each loop. 

{\footnotesize
\setlength{\bibsep}{1.5pt}
\bibliographystyle{unsrtnat}
\bibliography{references}
}

\onecolumn
\renewcommand{\thetable}{S\arabic{table}}\setcounter{table}{0}
\renewcommand{\thefigure}{S\arabic{figure}}\setcounter{figure}{0}
\section*{Supporting tables and figures}

\begin{table}[h]
\caption{SSVQE variants and optimizers for the $\As/\Is$ pair at the P8 starting geometry (same orbitals, pool and references). The errors are relative to exact diagonalization. ``Weighted (2,1)'' is the SSVQE with unequal weights of Nakanishi \textit{et al.}\cite{Nakanishi2019} The L-BFGS-B run stopped at the maximum number of generators (420). COBYLA was run on the fixed converged circuit, with the angles restarted from zero.}
\small
\centering
\begin{tabular}{lcccc}
\toprule
variant & error state 1 ($\Ha$) & error state 2 ($\Ha$) & generators & time (s)\\
\midrule
equal weights + diagonalization, BFGS & \num{4.8e-13} & \num{7.4e-13} & 56 & 1.1\\
weighted (2,1), BFGS & \num{7.0e-13} & \num{9.0e-13} & 64 & 1.4\\
weighted (2,1) + diagonalization, BFGS & \num{6.7e-13} & \num{8.8e-13} & 64 & 1.4\\
equal weights + diagonalization, L-BFGS-B & \num{2.8e-7} & \num{1.3e-7} & 420 & 8.6\\
equal weights + diagonalization, SLSQP & \num{7.4e-13} & \num{9.2e-13} & 56 & 2.2\\
equal weights + diagonalization, COBYLA & \num{1.1e-4} & \num{2.8e-4} & 56 & 156\\
\bottomrule
\end{tabular}
\end{table}

\begin{table}[h]
\caption{Values of the conditions of Table~\ref{tab:checks} for the eight classical candidates (SA-CASSCF(8,6)/6-31G**, states of Table~\ref{tab:sa}), in the order of that table. Slopes in \si{\Ha\per bohr}. C4: rms deviation of the loop gap from the linear cone (as a fraction) and exponent $p$; C10: exponent of the gap along the seam; C11: $\sigma_2$ with aug-cc-pVDZ. All the states are singlets (C7) and all the pairs are in one irrep with in-plane $\mathbf g$ and $\mathbf h$ (C8, apart from the coupling threshold). Below the rule: candidates that are not accepted; ``failed'' lists every condition that failed, including C11, which is not required, and $^w$ marks a warning. The last $1A''/2A''$ point lies on the $B_1/A_2$ seam in a region with two SA-CASSCF solutions, and its loop tests are considered inconclusive (Section~\ref{sec:disc-conditions}).}
\label{tab:S3}
\small
\resizebox{\textwidth}{!}{\begin{tabular}{lcccccccccccl}
\toprule
candidate & $R$, $r$ (\AA) & $E$ (eV) & C1 gap (\si{\Ha}) & C2 $\sigma_1$, $\sigma_2$ & C3 (bohr) & C4 rms, $p$ & C5 & C6 $|H_{IJ}|$ (\si{\Ha}) & C9 next state (\si{\Ha}) & C10 & C11 $\sigma_2$ & failed\\
\midrule
$\tilde X/\tilde B$ H--O--H & 0.265, 2.516 & 5.05 & $1.0\times10^{-7}$ & 0.1305, 0.1234 & $4.1\times10^{-7}$ & 0.001, 1.00 & all $-1$ & $3.1\times10^{-14}$ & 0.2988 & 2.00 & 0.1167 & none\\
$\tilde X/\tilde B$ O--H--H & 1.995, 0.861 & 5.36 & $3.6\times10^{-9}$ & 0.0154, 0.0048 & $1.6\times10^{-7}$ & 0.005, 1.00 & all $-1$ & $6.7\times10^{-14}$ & 0.0189 & 1.85 & 0.0054 & none\\
$\tilde A/\tilde I$ P8 & 1.588, 1.783 & 7.20 & $5.1\times10^{-7}$ & 0.064, 0.0156 & $1.4\times10^{-5}$ & 0.009, 1.00 & all $-1$ & $2.9\times10^{-14}$ & 0.0851 & 1.90 & 0.0152 & none\\
$\tilde A/\tilde I$ P7 & 2.199, 1.583 & 7.62 & $3.7\times10^{-7}$ & 0.0203, 0.0155 & $1.2\times10^{-5}$ & 0.013, 1.00 & all $-1$ & $8.7\times10^{-13}$ & 0.015 & 1.79 & 0.0155 & none\\
$\tilde B/\tilde D$ type & 0.815, 2.803 & 9.89 & $5.9\times10^{-8}$ & 0.0773, 0.0318 & $9.2\times10^{-7}$ & 0.008, 1.00 & all $-1$ & $2.0\times10^{-14}$ & 0.0463 & 2.02 & 0.0325 & none\\
\midrule
$2A'/3A'$ & 2.064, 2.775 & 9.04 & $4.4\times10^{-8}$ & 0.0014, $6.9\times10^{-4}$ & $3.2\times10^{-5}$ & 0.011, 1.00 & all $-1$ & $5.5\times10^{-14}$ & 0.0031 & 1.69 & $5.9\times10^{-4}$ & C2, C8, C9, C11\\
$2A'/3A'$ & 1.434, 5.165 & 9.03 & $5.8\times10^{-8}$ & $1.3\times10^{-4}$, $2.2\times10^{-5}$ & $1.3\times10^{-3}$ & 0.107, 1.00 & all $-1$ & $2.6\times10^{-14}$ & $9.9\times10^{-4}$ & --- & $2.1\times10^{-5}$ & C2, C8, C9, C11, C1$^w$, C3$^w$\\
$1A''/2A''$ & 1.425, 2.201 & 6.97 & $6.2\times10^{-7}$ & 0.0713, 0.0114 & $2.7\times10^{-5}$ & 4.926, 0.07 & $+1$ & $1.1\times10^{-14}$ & 0.1177 & 1.16 & 0.0127 & C4, C5, C10\\
\bottomrule
\end{tabular}}
\end{table}

\begin{figure}[h]
\centering
\includegraphics[width=\textwidth]{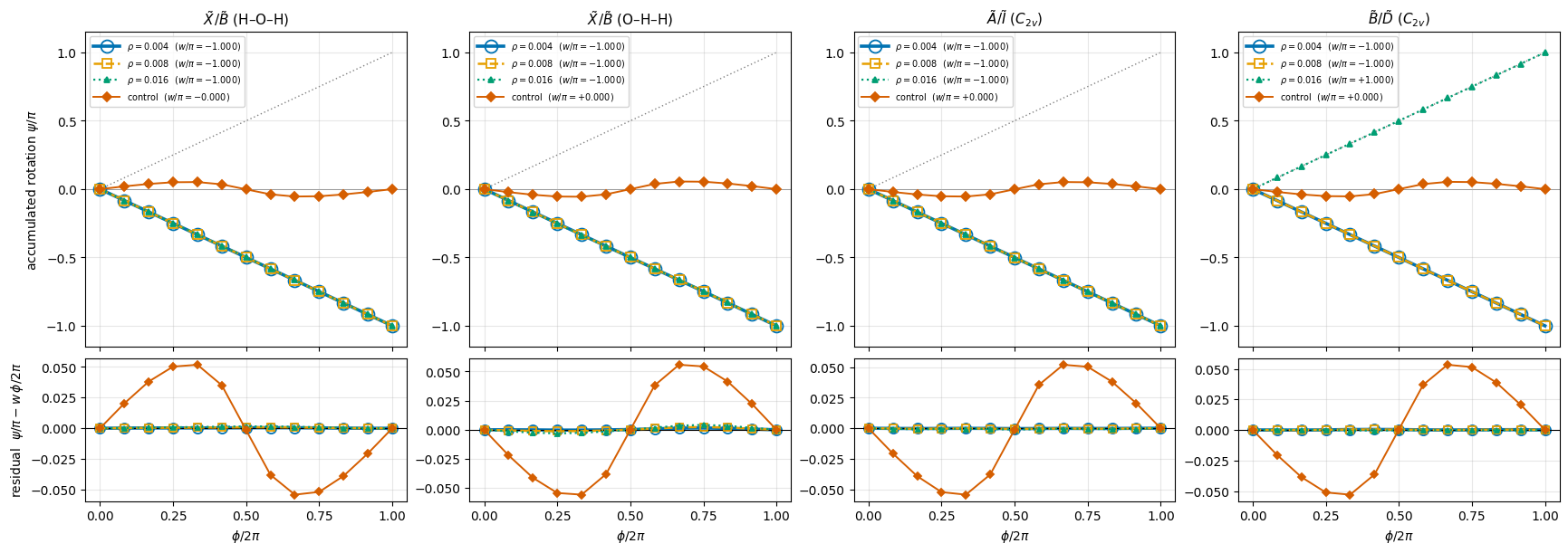}
\caption{Mixing angle of the SSVQE adiabatic pair accumulated around each loop (called $\psi$ in the panels), in units of $\pi$, as a function of the loop angle $\phi/2\pi$. Open circles, open squares and filled triangles: enclosing loops with $\rho=0.004$, 0.008 and \SI{0.016}{bohr}; diamonds: control loop. Dotted lines: $\pm\phi/2$. Top: the angle; the legends give its total change $w/\pi$ ($\pm1$ around every CI and 0 on every control loop; the sign of $w$ depends on the arbitrary sign of the first states). Bottom: deviation from a uniform rotation.}
\end{figure}

\end{document}